\documentclass[11pt,a4paper]{article}

\usepackage[utf8]{inputenc}
\usepackage[T1]{fontenc}

\usepackage{amsmath}
\usepackage{amssymb}
\usepackage{amsfonts}
\usepackage{mathtools}
\usepackage{bm}

\usepackage{graphicx}
\usepackage{booktabs}

\usepackage{geometry}
\usepackage{setspace}
\usepackage{authblk}

\usepackage[hidelinks]{hyperref}

\begin{document}


\title{
An equipartition theorem for position-dependent mass particles
}

\author[1,2]{Ignacio S. Gomez\thanks{E-mail: ignacio.gomez@uesb.edu.br}}

\affil[1]{
Departamento de Ciências Exatas e Naturais, Universidade Estadual do Sudoeste da Bahia,
			    BR 415, Itapetinga - BA, 45700-000, Brazil
}
\affil[2]{
PROFÍSICA – Programa de Pós-Graduação em Física, 
Universidade Estadual de Santa Cruz, 45650-000 Ilhéus, BA, Brazil
}
\author[1]{Matheus G. A. Santos\thanks{E-mail: 202310403@uesb.edu.br}}

\author[1,2]{Ronaldo Thibes\thanks{E-mail: thibes@uesb.edu.br}}

\date{}

\maketitle


\begin{abstract}
We study a generalization of the equipartition theorem (called PDM ET) for systems composed of position-dependent mass particles, constituting a scenario typically employed to model heterostructures, inhomogeneous semiconductors and quantum wells, among others.  
Morse and Posch-Teller potentials, along with Tsallis and Kaniadakis inherited position-dependent masses, are characterized in an unified way by the PDM ET. Moreover, the PDM ET is consistent with the conservation of energy for PDM particles, bringing out an intuitive image for the dynamics in the PDM scenario and bridging the gap about the topic in the literature.

\end{abstract}


\section{Introduction}
\label{intro}
The equipartition theorem (ET) constitutes one of the most valuable tools in physics, not only because of its wide applicability range to predict kinetic degrees of freedom, heat capacities, properties of stars and similar features, but also because it reveals one of the deepest connections between the classical microscopic and macroscopic descriptions of a system\cite{Maxwell1860,Boltzmann1876}. In its traditional and pedagogical form, it establishes the average kinetic energy per particle (in a monoatomic ideal gas) as $\frac{3}{2}k_BT$, being $k_B$ the Boltzmann constant and $T$ the temperature of the gas.
The concept behind the term ``equipartition" is that, in thermal equilibrium, the total kinetic energy is shared on average among all independent parts of the system\cite{Maxwell1860}. 
Several discoveries and developments motivated the standard form of the equipartition theorem we actually know in terms of mean values over the degrees of freedom \cite{Boltzmann1876,Rayleigh1900}.
The ET was proposed in 1843--1845 \cite{Maxwell1860,Boltzmann1876}
by Waterson, while in 1859 Maxwell claimed that the kinetic energy of a gas must be equally divided between linear and rotational energy. In 1876, Boltzmann extended the equipartition theorem to all the independent components of a system. 
Along the 1870s, discrepancies between the experimental observations of the heat capacities of gases and their theoretical predictions raised matters about the validity of the equipartition theorem, thus leading to the suggestion by Einstein in 1906 that the anomalies aforementioned implied the necessity of constructing a new quantum theory of matter \cite{Einstein1907}.    

On the side of heterogeneous systems, along several decades, there has been a manifest growing interest of extending specific results to condensed matter physics. The Bloch theorem, adapted to characterize wavefunctions in inhomogeneous conductors, and the requirement of Hermiticity lead to a Hamiltonian provided with a position-dependent kinetic term that resembles an effective position-dependent mass (PDM), thus giving place to the ordering problem \cite{Bastard1981,vonRoos1983}. Further developments 
were proposed to attend different issues such as Schrödinger equations in inhomogeneous systems, Galilean invariance and semiconductors \cite{LevyLeblond1995,Mustafa2019}.    
Simultaneously and motivated by nonextensive entropic forms, algebraic structures and generalized operators were developed, with an associated PDM as a common element to all these formalisms \cite{Tsa88,Plastino1999,Niv03,Bor04}. Consequently, the emerging cornerstone of the ordering problem, nonextensive algebraic structures and their generalized operators ended up 
generating the technical concept of PDM \cite{CostaFilho2011,Costa-Gomez-2020}.  In fact, the notions underlying 
PDM systems have been successfully applied in diverse contexts, from which we mention PDM Schrödinger equations with quasi-periodic potentials \cite{Costa-Gomez-2020}, mappings of an unknown potential onto the harmonic one \cite{CASAJr-2013}, PDM Fokker-Planck equation \cite{Costa-Gomez-Borges, Gomez-Jesus-Thibes}, superstatistics \cite{Gomez-Santos-Thibes}, connections between generalized entropies \cite{daCostaGomezReisThibes}  and astrophysics \cite{PLastrophysics}, among others.

The goal of this work is to provide an ET for PDM systems, by assuming the validity of the ET in the deformed space inherited by the PDM, which links univocally the PDM with the potential and also bridges a gap concerning the ET for PDM particles in the literature.  We start below by presenting the basics for the development of the work.  Next,
we illustrate with the PDMs associated to Tsallis and Kaniadakis statistics along with the Morse and Posch-Teller potentials. Finally, by the end of the letter, we outline some conclusions and perspectives.



\section{Equipartition theorem}

 Given a Hamiltonian $H$, the Equipartition Theorem (ET) establishes that any degree of freedom $x$ appearing in $H$ in the quadratic form $Ax^2$ ($A$ being a constant)  has an average energy of $(1⁄2)k_BT$ in thermal equilibrium. 
 We consider the partition function $Z_x$ corresponding to $x$
 \begin{equation}\label{PF}
     Z_x=\int e^{-\beta Ax^2}dx=\sqrt{\frac{\pi}{\beta A}},
 \end{equation}
 which corresponds to a factor in the total partition function $Z=\prod_{x}Z_x$, with the product considered over all degrees of freedom $x$. 
 It is worth mentioning that in \eqref{PF}, we assume that $\beta A$ is sufficiently large, hence the exponential decays very fast when $x$ moves away from zero and the integration limits can always be substituted by $-\infty$ and $\infty$.
 Thus, the mean energy associated to $x$ is simply
 \begin{equation}\label{ET}
     \langle H_x \rangle=-\frac{\partial \ln Z_x}{\partial \beta}=\frac{1}{2\beta}=\frac{1}{2}k_BT.
 \end{equation}
\section{
Position-dependent mass systems}

The progress of nonextensive statistics \cite{Tsa88, Tsa96, Gom-Bor18, Kan02, Kan13, tsallis-book, Tir16} has driven the development of some of their associated mathematical structures, in particular
the $\kappa$-algebra \cite{Kan02,Kan13} and
the $q$-algebra \cite{Niv03,Bor04}, respectively related to Kaniadakis and Tsallis statistics.
The prescriptions for PDMs $m_{q,\kappa}(u)$,
associated to the $q$-algebra and $\kappa$-algebra, allow us to define arbitrary deformations $\eta=\eta(x)$ 
of the position $x$ given by
\cite{Costa-Gomez-2020}
\begin{equation}\label{PDM-prescription}
    \textrm{d}\eta=\sqrt{\frac{m(x)}{m_0}}\textrm{d}x.
\end{equation}
For the Tsallis PDM $m_q(x)$ case, \eqref{PDM-prescription} 
establishes a canonical trasformation map between the quantum harmonic oscillator 
with deformed momentum operator and the Morse quantum oscillator \cite{CASAJr-2013}.
Replacing $\eta(x)$ by the $q,\kappa$-differentials of the $q,\kappa$-algebra \cite{Bor04,Kan02} 
    $d_q x = \frac{dx}{1+(1-q)x}$ 
     and   $d_\kappa x = \frac{dx}{\sqrt{1+\kappa^2x^2}}$
in \eqref{PDM-prescription},
we obtain
\begin{subequations}
\label{PDMs}
\begin{align}
    m_{q}(x)&=\frac{m_0}{\left[1+(1-q)x \right]^2}\,,\\
    m_{\kappa}(x) &=\frac{m_0}{1+\kappa^2 x^2}\,,
\end{align}
\end{subequations}
for the PDMs of the $q,\kappa$-algebras 
with $m_0$ denoting the constant mass case. 
From the $q,\kappa$ differentials 
follow the $x_{q,\kappa}$ deformed numbers \cite{Bor04,Kan02}
\begin{subequations}\label{deformation-number}
\begin{align}
        x_q &= \int dx_q = \frac{1}{1-q}\ln(1+(1-q)x)=\ln (e_q(x)),\\
x_\kappa &= \int dx_\kappa = \frac{1}{\kappa}  \operatorname{arcsinh} {(\kappa x)} = \ln (e_\kappa(x)),
\end{align}
\end{subequations}
with $e_{q,\kappa}(x)$ denoting the $q,\kappa$ deformed exponential functions associated to the $q,\kappa$-algebra. 
Notice that, by taking the limits $q\rightarrow1$ and $\kappa\rightarrow0$ in the above definitions, the $q,\kappa$-differentials, the $q,\kappa$ deformed numbers, the $q,\kappa$ exponentials and the PDMs recover the usuals differential $dx$, number $x$ and exponential $e^x$ as well as the constant mass $m_0$, thus emphasizing the alternative role of the entropic indexes $q,\kappa$ as deformation.  It is also worth mentioning that an interesting homotopy connecting the two PDMs in \eqref{PDMs}, as well as the deformations \eqref{deformation-number}, has been discussed in references \cite{Gomez-Jesus-Thibes, daCostaGomezReisThibes}.

\section{Equipartition theorem in the presence of position-dependent mass particles}

In order to obtain a generalization of the ET in the context of PDM particles, we postulate the validity of the partition function of the degree of freedom $x$ \eqref{PF} but in the deformed degree of freedom $\eta=\eta(x)$, that is, 
\begin{equation}\label{deformed-PF}
 Z_\eta=\int e^{-\beta A\eta^2}d\eta=\sqrt{\frac{\pi}{\beta A}},
 \end{equation}
which can be equivalently expressed in terms of the degree of freedom $x$ with the help of the PDM prescription \eqref{PDM-prescription} as 
\begin{equation}\label{PDM-PF}
Z_{x}^{(\textrm{PDM})}=\int e^{-\beta A\eta(x)^2}\sqrt{\frac{m(x)}{m_0}}dx=\sqrt{\frac{\pi}{\beta A}}.
 \end{equation}
The superscript $^{(\textrm{PDM})}$ indicates that the partition function $Z_{x}^{(\textrm{PDM})}$ refers to a degree of freedom $x$ of a particle with a PDM $m(x)$ given by the prescription \eqref{PDM-prescription}. Two important consequences follow from \eqref{PDM-PF}. First, the mean energy associated to $x$ in the presence of the PDM $m(x)$ remains the same as in the standard case, i.e.,
\begin{equation}\label{PDM-ET}
     \langle H_x^{(\textrm{PDM})} \rangle=-\frac{\partial \ln Z_x^{(\textrm{PDM})}}{\partial \beta}=\frac{1}{2\beta}=\frac{1}{2}k_BT,
 \end{equation}
which guarantees the validity of the equipartition theorem for position-dependent particles. Second, the PDM partition function \eqref{PDM-PF} establishes a biunivocal relationship between the PDM $m(x)$ and the type of potential $V(x)$ allowed for preserving the ET in the PDM scenario. From \eqref{PDM-PF}, we can deduce the potential $V(x)$ associated to $m(x)$, thus obtaining the following relationship, which we call here the \emph{PDM equipartition theorem} (PDM ET):
\begin{equation}\label{potential-PDM}
    \langle H_x^{(\textrm{PDM})} \rangle=\frac{k_BT}{2}   \Longleftrightarrow  
    \begin{cases}  V(x)=A\eta(x)^2, \\dx\rightarrow \sqrt{\frac{m(x)}{m_0}}dx .\end{cases}
\end{equation}
Equation \eqref{potential-PDM} is a generalization of the equipartition theorem for a particle with a PDM $m(x)$, being $m_0$ the constant mass case. The potential $V(x)$ strongly depends on the PDM, with the quadratic form present in $\eta(x)^2$ and the integration now weighted by $\sqrt{m(x)/m_0}$.

\section{Applications}
We illustrate the physical content of the PDM ET with four emblematic examples.
The first and second ones correspond to the Tsallis and Kaniadakis PDMs (4a) and (4b) while the third and fourth ones are given by the Morse and Posch-Teller potentials. Withal, we include a brief discussion regarding the conservation energy in the PDM scenario prescribed by the PDM Equipartition Theorem.

\subsection{Equipartition theorem for the Tsallis and Kaniadakis position-dependent masses and their associated potentials}

In order to compare the ET for the Tsallis and Kaniadakis PDMs given by (4a) and (4b), we set $1-q=\kappa=\gamma$, being $\gamma\rightarrow 0$ the limit where both deformations go to zero. In both cases $\eta(x)$ is simply the deformation $x_q$ and $x_\kappa$ given by (5a) and (5b), so due to the PDM ET \eqref{potential-PDM} we find that the corresponding PDM potentials are 
\begin{subequations}\label{deformation-potentials}
\begin{align}
    V_{\gamma}^{(\textrm{Tsallis})}(x) &= A\Bigg(\frac{\ln(1+\gamma x)}{\gamma}\Bigg)^2 \,, \label{deformation-potentials-a}\\
V_{\gamma}^{(\textrm{Kaniadakis})}(x) &= A\Bigg(\frac{\textrm{arcsinh}{(\gamma x)}}{\gamma}\Bigg)^2 \,, \label{deformation-potentials-b}
\end{align}
\end{subequations}
where $A$ is a constant with units of energy, which we assume equal for both potentials for easier comparison.
In Fig. 1, we show the curves of the dimensionless potentials 
$V_{\gamma}^{(\textrm{Tsallis})}(x)/A$ and $V_{\gamma}^{(\textrm{Kaniadakis})}(x)/A$ and compare their behavior for different values of $\gamma$ with $\xi$ a characteristic length of the system. We see that the PDMs give arise to effective confined potentials, where the Tsallis case has a divergence for $x/\xi=\frac{1}{\gamma}$, thus allowing to model a potential with singularity. Moreover, from Eqns. \eqref{deformation-potentials} we have they satisfy the following asymmetry and symmetry regarding the deformation parameter $\gamma$: $V_{\gamma}^{(\textrm{Tsallis})}(-x)=V_{-\gamma}^{(\textrm{Tsallis})}(x)$ and $V_{\gamma}^{(\textrm{Kaniadakis})}(x)=V_{-\gamma}^{(\textrm{Kaniadakis})}(x)$, which is also illustrated in Fig. 1 for $\gamma=\pm0.5$. This is a consequence of the asymmetry and the symmetry of the Tsallis and Kaniadakis deformation number functions \eqref{deformation-number}.
\begin{figure}
    \centering
\includegraphics[width=0.75\linewidth]{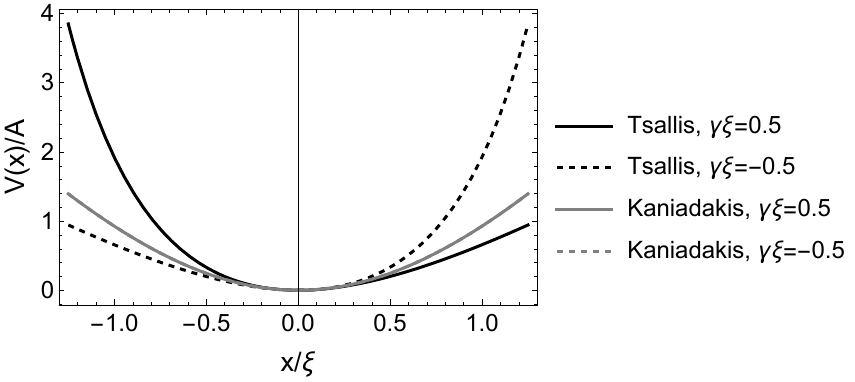}
    \caption{Comparison of the (dimensionless) potentials $V_{\gamma}^{(\textrm{Tsallis})}$ and $V_{\gamma}^{(\textrm{Kaniadakis})}$ origintated from PDM functions \eqref{PDMs} for different values of the parameter $\gamma$. }
    \label{fig1}
\end{figure}
\subsection{Morse and Posch-Teller potentials and their associated position-dependent masses}
The Morse potential $V_M$ \cite{CASAJr-2013} models the potential energy of a diatomic molecule in a simple way. If $x$ represents the distance between two atoms, we have 
\begin{equation}\label{Morse}
 V_M(x)=A(1-e^{-\alpha x})^2\,, 
\end{equation}
with $A$ the dissociation energy and $\alpha$ an inverse length associated to the curvature of the potential at the origin. 
Complementarily, the Posch-Teller potential \cite{PoschlTeller1933,Oliveira2013} actually stands for a 
class of potentials $V_{PT}$ which, when introduced in the one-dimensional Schrödinger equation, leads to a solvable problem in terms of special functions.  Specifically, we consider the Posch-Teller symmetric type potential \cite{Oliveira2013}
\begin{equation}\label{Posch-Teller}
 V_{PT}(x)=A\tanh^2({\alpha x}), 
\end{equation}
with $\alpha>0$ denoting the inverse spatial width range like in the Morse potential case. Again, we use the same energy constant $A$ 
in both Morse and Posch-Teller potentials for comparative purposes.  
By employing the PDM equipartition theorem \eqref{potential-PDM} on the Morse \eqref{Morse} and Posch-Teller \eqref{Posch-Teller} potentials, we obtain the following corresponding deformations
\begin{subequations}\label{deformation-MorsePosch}
\begin{align}
   \eta_M(x) &= 1-e^{-\alpha x} \,,  \\
\eta_{PT}(x) &= \tanh(\alpha x) \,,
\end{align}    
\end{subequations}
which we call, respectively, Morse and Posch-Teller deformations.
Using the PDM prescription \eqref{PDM-prescription}, equivalently $m(x)=m_0(d\eta/dx)^2$, we obtain the PDMs for Morse and PDM Posch-Teller as  
\begin{subequations}\label{PDM-MorsePosch}
\begin{align}
   m_M(x) &=m_0\alpha^2e^{-2\alpha x} \label{PDM-MorsePosch-a} \,,\\
m_{PT}(x) &= m_0\alpha^2\textrm{sech}^4(\alpha x)\,. \label{PDM-MorsePosch-b}
\end{align}    
\end{subequations}

\subsection{Equipartition theorem for Morse and Posch-Teller oscillator gases of non-interacting PDM particles}
First, we analyze the Morse oscillator case. Consider a set of non-interacting PDM particles subjected to the Morse potential $V_M(x)$ given by \eqref{Morse} and provided with the PDM $m_M(x)$ given by \eqref{PDM-MorsePosch-a}, with $\alpha>0$. 
By the prescription \eqref{PDM-PF}, the PDM partition function reads
\begin{eqnarray}\label{ET-Morse-PF}
Z_x^{(\textrm{Morse,PDM})}=\int e^{-\beta V_M(x)}\sqrt{\frac{m_M(x)}{m_0}}dx\nonumber \\
=\int e^{-\beta D\eta_M^2}d\eta_M =\sqrt{\frac{\pi}{\beta D}}
\,,
\end{eqnarray}
from which we have
\begin{equation}\label{PDM-ET-exemplo-Morse}
    \langle H_x^{(\textrm{Morse,PDM})} \rangle=-\frac{\partial \ln Z_x^{(\textrm{Morse,PDM})}}{\partial \beta}=\frac{1}{2\beta}=\frac{1}{2}k_BT
    \,,
\end{equation}
representing an Equipartition Theorem for  particles with the exponential PDM $m_M(x)$ \eqref{PDM-MorsePosch-a} and subjected to the Morse potential $V_M(x)$ \eqref{Morse}. 

Next, we analyze the Posch-Teller case and consider non-interacting PDM particles subjected to the Posch-Teller potential $V_{PT}(x)$ of Eq. \eqref{Posch-Teller} and provided with the PDM $m_{PT}(x)$ given by \eqref{PDM-MorsePosch-b}.  
From \eqref{PDM-PF}, the PDM partition function now reads
\begin{eqnarray}\label{ET-PoschTeller-PF}
Z_x^{(\textrm{Posch-Teller,PDM})}=\int e^{-\beta V_{PT}(x)}\sqrt{\frac{m_{PT}(x)}{m_0}}dx
=\int e^{-\beta A\eta_{PT}^2}d\eta_{PT} =\sqrt{\frac{\pi}{\beta A}} \,.
\end{eqnarray}
Thus, similarly, we have
\begin{eqnarray}\label{PDM-ET-exemplo-Posch-Teller}
    \langle H_x^{(\textrm{Posch-Teller,PDM})} \rangle=-\frac{\partial \ln Z_x^{(\textrm{Posch-Teller,PDM})}}{\partial \beta}
    =\frac{1}{2\beta}=\frac{1}{2}k_BT.
\end{eqnarray}
\subsection{Energy conservation in the PDM Equipartition Theorem scenario}
\begin{figure}
    \centering
\includegraphics[width=0.5\linewidth]{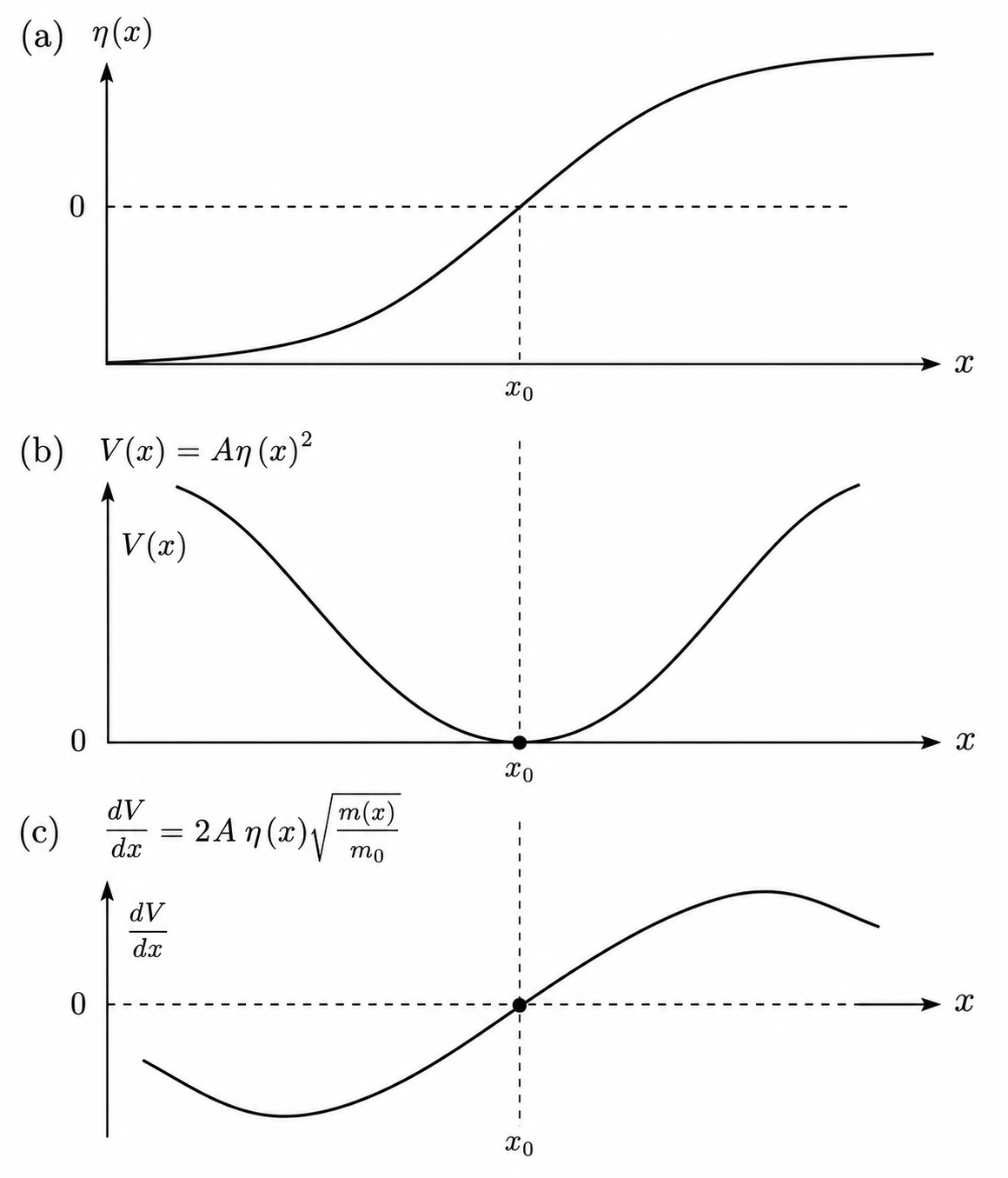}
    \caption{An illustration of the relationships between the deformation $\eta(x)$, the potential $V(x)=A\eta(x)^2$ and $dV/dx$ consistent with the PDM Equipartition Theorem \eqref{PDM-ET}. When the potential has a minimum the product $m(x)(dx/dt)^2$, which represents the kinetic energy in the PDM scenario, becomes zero. The turning back points corresponds to maximum values of $m(x)(dx/dt)^2$.}
    \label{fig2}
\end{figure}

As a final step, we end our approach to the PDM ET with a contextualized conservation of energy analysis. Assuming energy conservation in the deformed $\eta$-space and using $m(x)=m_0(d\eta/dx)^2$, we have 
\begin{eqnarray}\label{PDM-CE}
    E = \textrm{constant}= \frac{m_0}{2}\left(\frac{d\eta}{dt}\right)^2+\widetilde{V}(\eta)&=&\nonumber \\ =\frac{m_0}{2}\left(\frac{d\eta}{dx}\right)^2\left(\frac{dx}{dt}\right)^2+A\eta(x)^2 \nonumber\\
    = \frac{m(x)}{2}\left(\frac{dx}{dt}\right)^2+V(x) \,, \quad V(x)&=&A\eta(x)^2 \,,
\end{eqnarray}
which is the conservation energy relation for PDM particles consistent with the PDM Equipartition Theorem \eqref{potential-PDM}. We emphasize that \eqref{PDM-CE} follows as a natural consequence of the PDM Equipartition Theorem \eqref{potential-PDM}.
In Table \ref{table1}, we summarize the main properties of the PDM Equipartition Theorem for the cases studied.  Thus, we have seen that the Morse and Posch-Teller potentials, both of considerable relevance in molecular and atomic applications, can recover an Equipartition Theorem -- but with a variable mass that depends on the specific form of the potential. On the other hand, Tsallis and Kanadiakis PDMs correspond to a logarithmic-type and an arcsinh-type effective potentials \eqref{deformation-potentials}. In Fig. \ref{fig2}, we illustrate the deformation $\eta(x)$, the potential $V(x)=A\eta(x)^2$ (inherited by the position-dependent mass $m(x)=m_0(d\eta/dx)^2$) and $dV/dx$ behaviors established by the PDM Equipartition Theorem \eqref{PDM-ET}.
As it is clear from Fig. \ref{fig2}, for the case of a confining potential (depicted in panel (b)), given a fixed total energy, the equilibrium point corresponds to a zero value of the PDM kinetic term $\frac{m(x)}{2}(dx/dt)^2$, while when the particle achieves the turning back points the mass has a maximum value.    
\begin{table}[]
    \centering
    PDM Equipartition Theorem features \\
    \begin{tabular}{|c|c|}
    \hline
     \textbf{potential}    &  \textbf{position-dependent mass}\\
     \hline
     Tsallis \eqref{deformation-potentials-a}    &      $\frac{m_{q}(x)}{m_0}=\frac{1}{\left[1+(1-q) x \right]^2}$ \\
    \hline
    Kaniadakis \eqref{deformation-potentials-b}    &      $\frac{m_{\kappa}(x)}{m_0}=\frac{1}{1+(\kappa x)^2}$ \\
         \hline   
    Morse \eqref{Morse} & $\frac{m_M(x)}{m_0}=\alpha^2e^{-2\alpha x}$\\
    \hline
    Posch-Teller \eqref{Posch-Teller} & $\frac{m_{PT}(x)}{m_0} =\textrm{sech}^4(\alpha x)$\\
    \hline
    $V(x)=A\eta(x)^2$ & $\frac{m(x)}{m_0}=(d\eta/dx)^2$ \\
    \hline
    \end{tabular}
    \caption{Biunivocal correspondences between potentials and position-dependent masses, satisfying the Equipartition Theorem for PDM particles \eqref{PDM-ET}.}
    \label{table1}
\end{table}

\section{Conclusions}

In this work, we have explored a generalization of the Equipartition Theorem for particles provided with an arbitrary one-dimensional position-dependent mass. The contribution of our work results in several aspects that we enumerate as follows. 

\begin{enumerate}

\item[(I)] An Equipartition Theorem for PDM particles \eqref{potential-PDM} is obtained 
from the assumption of its validity in the deformation space $\eta=\eta(x)$, with the particularity that it connects biunivocally the potential $V(x)$ and the PDM $m(x)$ by means of the deformation $\eta=\eta(x)$. Moreover, this connection is consistent with previous studies concerning Morse potential, PDM displacement operators and quasi-periodic potentials derived by first principles. 

\item[(II)] Morse and Posch-Teller potentials that are relevant for modeling molecular interactions along with position-dependent masses inherited by Tsallis and Kaniadakis statistics are characterized in an unified 
way by the PDM Equipartition Theorem \eqref{potential-PDM}, where adequate PDMs for Morse and Posch-Teller potentials and associated effective for the Tsallis and Kaniadakis PDMs are unveiled.  

\item[(III)] The energy conservation in the deformed frame $\eta=\eta(x)$, given by \eqref{PDM-CE} for an harmonic potential $A\eta^2$, results compatible with the relationships prescribed by the PDM ET \eqref{potential-PDM} while preserves energy conservation for PDM particles.

\end{enumerate}



\section*{Acknowledgments}
ISG acknowledges support from Department of Exact
and Natural Sciences of the State University of Southwest
Bahia (UESB), Itapetinga, Bahia, Brazil and from PROFÍSICA (UESC), Ilhéus, Bahia, Brazil. 
ISG and RT acknowledge funding support from Conselho Nacional de Desenvolvimento Científico e Tecnológico (CNPq), grant numbers
316131/2023-7 and 305876/2026-0, respectively.
MGAS acknowledges support received as a CNPq scientific initiation scholarship fellow.

\section*{Declarations}

\subsection*{Funding}

Funding support from Conselho Nacional de Desenvolvimento Científico e Tecnológico (CNPq), grant numbers
316131/2023-7 (Ignacio S. Gomez) and 305876/2026-0 (Ronaldo Thibes), and support received as a CNPq scientific initiation scholarship fellow (Matheus G. A. Santos).

\subsection*{Availability of data and material}

Not applicable.

\subsection*{Competing interests}

The authors declare that there are no competing interests regarding this work.

\subsection*{Authors Contributions}

All authors contributed equally.


\end{document}